\documentclass[aps,prb,reprint,twocolumn]{revtex4-2}
\usepackage{amsmath,amssymb,graphicx,bm}
\usepackage[hidelinks]{hyperref}
\begin{document}
\title{Host-parity-dependent dynamics of a mobile impurity in a driven disordered Kitaev chain}
\author{A.V.~Sadovnikov$^{1-3}$ and A.N.~Rubtsov$^{1,4}$}
\affiliation{$^{1}$ Russian Quantum Center, Skolkovo IC, Moscow 121205, Russia} 
\affiliation{$^2$ Moscow Institute of Physics and Technology, 117303 Moscow, Russia}
\affiliation{$^3$ Sechenov University, 119435 Moscow, Russia}
\affiliation{$^4$ Department of Physics, Lomonosov Moscow State University, 119991 Moscow, Russia}

\begin{abstract}
We report numerical results signaling the effect of host fermion parity on the dynamics of a repulsively coupled mobile impurity in a driven disordered Kitaev chain. For an open six-site chain with weak chemical-potential disorder, the impurity--host interaction changes the relative energies of the lowest even- and odd-parity states, so that different initial-state preparations can select different conserved parity sectors. At the representative pairing amplitude $\Delta=2t_c$, with identical Hamiltonian parameters and driving protocol, the impurity moves away from its initial boundary in the even sector but remains near it in the odd sector. This contrast is observed both for evolution from the lowest interacting state in each sector and for a site-localized impurity suddenly introduced into the host. In the static-impurity limit, increasing the chemical potential makes interior impurity positions energetically favorable relative to the initial boundary in the even sector, but not in the odd sector. The difference between the two sectors in these relative energies is determined by the position dependence of the signed lowest Bogoliubov quasiparticle energy. A clean two-site example also illustrates how the effective impurity hopping can depend on host parity. These results suggest possible mechanisms for the contrasting dynamics, whose robustness against changes in chain length and disorder realization remains to be established.
\end{abstract}
\maketitle

\section{Introduction}
The spatial dynamics of a mobile impurity coupled to a superconducting host can provide information about the quantum state of the host. Pairing affects the properties of polarons in Fermi superfluids~\cite{yi2015polarons,hu2022crossover,qin2019polaron} and the spectroscopic response of heavy impurities~\cite{wang2022heavy}. In a lattice with open boundaries, the impurity also responds to spatial variations of its electronic environment. For example, boundary-induced density oscillations can modify the equilibrium impurity distribution~\cite{isaule2026mobile}.

The Kitaev chain~\cite{kitaev2001unpaired} provides a simple model for studying impurity dynamics in a superconducting host with conserved fermion parity. Short Kitaev chains have been realized using coupled quantum dots~\cite{dvir2023realization,bordin2025enhanced}. In a finite chain, the energies of the lowest even and odd states can cross upon variation of the Hamiltonian parameters, and the crossing positions are sensitive to disorder~\cite{hegde2016switches}. Under parity-conserving driving, a state cannot follow the instantaneous global ground state through a crossing into the opposite parity sector~\cite{hegde2015parity}. While earlier work investigated the dynamics of Majorana edge states~\cite{bermudez2010edge,sacramento2016edge}, here the spatial degree of freedom is that of a separate mobile impurity coupled to the host density.

In our previous equilibrium studies, a repulsive mobile impurity was found to preferentially occupy the boundaries of a Kitaev chain in certain parameter regimes~\cite{sadovnikov2026mobile,sadovnikov_disordered}. In the clean limit $t_c=\Delta$ and $\mu=0$, a boundary impurity perturbs fewer Majorana dimers than an impurity in the interior. Disorder and changes of the chemical potential compete with this energetic preference. The equilibrium density, however, does not determine the evolution under a finite-time sweep, for which fermion parity is conserved even if the instantaneous ground-state parity changes.

Here we report preliminary results on a different aspect of impurity motion: its dependence on the conserved fermion parity of the superconducting host. We compare evolution from the interacting ground state with evolution after a site-localized impurity is suddenly introduced into the host. In the parameter range studied, the impurity--host interaction can change the ordering of the lowest even- and odd-parity states, so the two preparations can select different sectors. Our main observation is that the impurity exhibits markedly different spatial dynamics in the two parity sectors even when the Hamiltonian and driving protocol are identical. We examine this effect separately for each preparation and calculate the lowest electronic energies for an impurity fixed at different lattice sites. We also use a clean two-site chain to illustrate how host parity can affect the effective impurity hopping. The numerical results are restricted to a six-site chain and a single disorder realization.

\section{Model and methods}\label{sec:model}
We consider an open Kitaev chain coupled to one mobile impurity. The Hamiltonian is
\begin{equation}\label{eq:H}
 H(t)=H_c(t)+H_d+H_{\rm int},
\end{equation}
where
\begin{equation}
    \begin{aligned}
        H_c(t)= &\sum_{j=1}^{N-1}\big[-t_c c_j^\dagger c_{j+1}
+\Delta c_j^\dagger c_{j+1}^\dagger+\mathrm{H.c.}\big] \\
&-\sum_{j=1}^N[\mu(t)+w_j]n_j^c,\label{eq:host}
    \end{aligned}
\end{equation}
\begin{equation}
    H_d={}-t_d\sum_{j=1}^{N-1}(d_j^\dagger d_{j+1}+\mathrm{H.c.}),
\end{equation}
\begin{equation}
    H_{\rm int}=U\sum_{j=1}^N n_j^c n_j^d.
\end{equation}
Here $c_j$ and $d_j$ annihilate a host fermion and an impurity, respectively, and $n_j^c=c_j^\dagger c_j$, $n_j^d=d_j^\dagger d_j$. The impurity is distinguishable from the host fermions and we restrict its particle number to $N_d=1$. The pairing amplitude $\Delta$ is real and fixed during each evolution.

We set $t_c=\hbar=1$ and use the lattice spacing as the unit of length. For the numerical calculations we use $N=6$, $t_d=0.1$, $U=10$, and disorder amplitude $W=0.25$. A single realization of independent uniform disorder in $[-W,W]$ is used in all six-site calculations:
\begin{equation}
\begin{split}
\mathbf w\simeq(&0.015157,0.234042,0.215951,\\
&-0.008867,0.146950,0.167122).
\end{split}
\end{equation}
The disorder values in the equation above are rounded to six decimal places. The uniform chemical potential completes one cycle,
\begin{equation}\label{eq:drive}
\mu(t)=\frac{\mu_{\max}}2\left[1-\cos\left(\frac{2\pi t}{T}\right)\right],
\end{equation}
with $\mu_{\max}=5$ and $T=200$. This is a drive relative to a prescribed superconducting pairing field of fixed phase and amplitude, as in an effective proximity-coupled model. The order parameter is not evolved self-consistently.

\subsection{Parity sectors and preparation}
Although pairing does not conserve the host particle number $N_c=\sum_j n_j^c$, it changes it only by two. Thus
\begin{equation}\label{eq:symmetry}
 [H(t),N_d]=[H(t),\mathcal P_c]=0,\qquad
 \mathcal P_c=(-1)^{N_c}.
\end{equation}
The time-evolution operator therefore commutes with $\mathcal P_c$. The even ($P=+1$) and odd ($P=-1$) blocks of the interacting Hamiltonian each have dimension $N2^{N-1}$. A crossing between the lowest energies of the two blocks does not permit a transition between them. The conservation law constrains the accessible states but does not itself impose a vanishing impurity current.

Let $|G_P\rangle$ and $|g_P\rangle$ denote the lowest states of the interacting Hamiltonian $H(0)$ and of the isolated host $H_c(0)$, respectively, in sector $P$. We use two preparations:
\begin{align}
 |\psi_{\rm g,P}(0)\rangle&=|G_P\rangle,\label{eq:ground}\\
 |\psi_{\rm q,P}(0)\rangle&=|1\rangle_d\otimes|g_P\rangle.\label{eq:quench}
\end{align}
For the pairing scans we choose $P$ by minimizing the initial interacting energy in Eq.~\eqref{eq:ground} or the initial isolated-host energy in Eq.~\eqref{eq:quench}, respectively. For comparison at fixed Hamiltonian parameters, we prepare the lowest state of each parity sector separately, using the same two preparation procedures. In both cases the subsequent evolution is governed by Eq.~\eqref{eq:H}. The product state in Eq.~\eqref{eq:quench} is generally not an eigenstate of $H(0)$: the impurity hopping and interaction act from $t=0$. Consequently, the localized product state may evolve even without a chemical-potential drive.

The impurity density is $p_j(t)=\langle n_j^d\rangle_t$, with $\sum_j p_j=1$. We characterize it by
\begin{align}
X_d(t)&=\sum_{j=1}^N j p_j(t),\\
\mathrm{IPR}_d(t)&=\sum_{j=1}^N p_j^2(t),\\
\sigma_d^2(t)&=\sum_{j=1}^N[j-X_d(t)]^2 p_j(t).
\end{align}
The center of mass measures the mean impurity position, while the IPR ($1/N\leq\mathrm{IPR}_d\leq1$) and the variance characterize the concentration and spatial spread of its density. We use these quantities to characterize redistribution within the finite chain, not to establish Anderson localization. For the localized preparation, the displacement is $X_d(t)-1$.

\subsection{Numerical procedure}
The pairing scans are performed in the occupation-number basis using exact diagonalization for the initial states, with $\Delta=0,0.1,\ldots,10$. The time evolution is evaluated using the midpoint exponential in a Krylov subspace,
\begin{equation}
 |\psi(t+\delta t)\rangle\simeq
 e^{-i\delta t H(t+\delta t/2)}|\psi(t)\rangle,
\end{equation}
with $\delta t=0.001$. The additional parity-resolved trajectories at $\Delta=2$ are independently obtained by adaptive eighth-order Runge--Kutta integration (DOP853, relative tolerance $2\times10^{-9}$, absolute tolerance $2\times10^{-11}$) in the same occupation-number basis. Their observables are sampled at intervals of $0.5$. The maximum deviation of the state norm squared from unity at the sampled times is below $8\times10^{-8}$; probabilities for these controls are normalized when evaluating observables. This independent calculation provides a separate parity-resolved comparison at $\Delta=2$; a systematic time-step convergence analysis of the pairing scans remains to be performed.

\section{Host parity and impurity dynamics}\label{sec:results}
\subsection{Parity of the initial state}
\begin{figure}[!t]
\centering\includegraphics[width=\columnwidth]{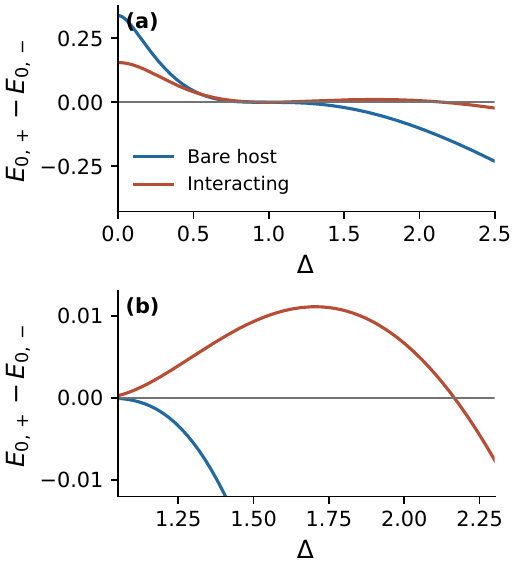}
\caption{Difference $\delta E=E_{0,+}-E_{0,-}$ between the lowest even and odd energies at $\mu=0$ for the isolated host and interacting system. Positive values correspond to an odd ground state. (a) Overview of the weak- and intermediate-pairing region; (b) enlarged energy scale around the interaction-induced shift of the parity switch. The remaining parameters are given in Sec.~\ref{sec:model}.}\label{fig:split}
\end{figure}
Figure~\ref{fig:split} compares the energy differences between the two parity sectors of the isolated and interacting systems. On the pairing grid used for the dynamical scans, the interacting ground state is odd up to $\Delta=2.1$, except at $\Delta=1$, and even from $\Delta=2.2$ onward. On the same grid, the isolated host is even from $\Delta=1.1$ onward in the interval shown in Fig.~\ref{fig:split}. Hence the two preparations select opposite parity for the sampled amplitudes $1.1\leq\Delta\leq2.1$. At $\Delta=2$, the energy difference changes from $-0.101$ for the isolated host to $+0.00667$ for the interacting system. The repulsive impurity therefore reverses the relative ordering of the parity sectors in this sample.

At $\Delta=1$, the interacting splitting is only about $-6.1\times10^{-7}$. The even-parity initial state at this sampled amplitude is consistent with the calculated energy ordering. The splitting is very small, and the pairing grid does not resolve the extent of the even-parity region around this point. We do not base the main parity-resolved comparison on this nearly degenerate point. These changes of the initial ground-state parity as a function of $\Delta$ must not be confused with parity transitions during evolution, which are forbidden by Eq.~\eqref{eq:symmetry}.

\subsection{Evolution for the two preparations}
\begin{figure*}[!t]
\centering\includegraphics[width=0.92\textwidth]{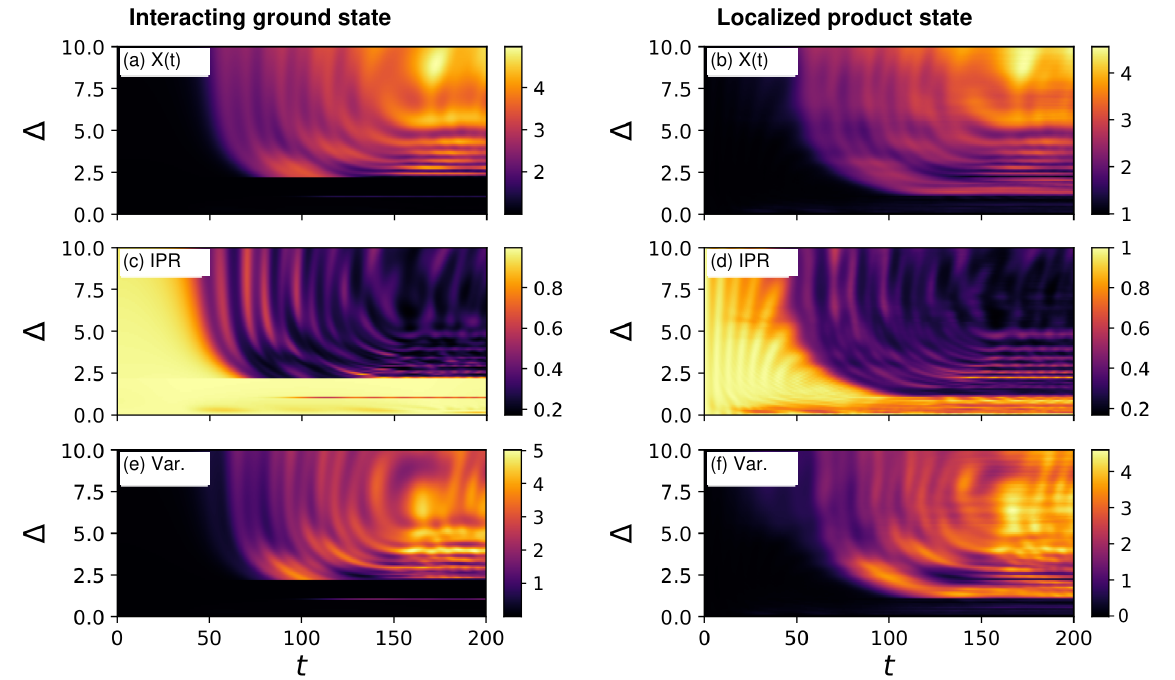}
\caption{Impurity dynamics for evolution from the interacting ground state (left) and the localized product state (right). Rows show the center of mass $X_d$, the spatial IPR, and the variance $\sigma_d^2$, respectively. Each horizontal cut represents a separate trajectory at fixed $\Delta$, with its parity selected by the corresponding initial state. The sweep reverses at $t=100$ and ends at $t=200$. Parameters are $N=6$, $t_d=0.1$, $U=10$, $W=0.25$, and $\mu_{\max}=5$. Each panel has its own color scale.}\label{fig:maps}
\end{figure*}
Figure~\ref{fig:maps} shows the spatial response over the pairing scan. For the interacting-ground-state preparation, the initial density is concentrated near site 1. Over most of the odd-parity range the center remains close to its initial position, the IPR stays near unity, and the variance remains small. Thus the impurity remains concentrated near the initial boundary throughout the cycle. At the sampled even-parity point $\Delta=1$, the IPR decreases without a large displacement of the center of mass. From $\Delta=2.2$ onward, the even-sector trajectories exhibit a pronounced increase of the center and variance and a reduction of the IPR. The motion is oscillatory and persists during the return sweep. At $\Delta\simeq9$, the center approaches site 5 late in the cycle. The increase in the center of mass shows that the impurity moves away from its initial boundary; the decrease in IPR and the increase in variance indicate that its density spreads over multiple sites. A uniform density is not required for either effect.

For the localized product state, the initial density is the same at every pairing amplitude, $p_j(0)=\delta_{j1}$. The onset of appreciable displacement shifts to weaker pairing. In particular, near $\Delta=2$, the impurity moves appreciably away from the initial edge whereas the interacting-ground-state preparation remains confined. The parity comparison in Fig.~\ref{fig:split} shows that the two preparations select opposite sectors in this interval. From $\Delta=2.2$ onward on the sampled grid, both preparations select even parity and exhibit substantial redistribution, although their detailed time dependence differs. Because the initial states have different impurity--host correlations and energies, the two heat maps alone do not isolate the influence of parity.

\subsection{Comparison at fixed pairing amplitude}
\begin{figure*}[!t]
\centering\includegraphics[width=0.87\textwidth]{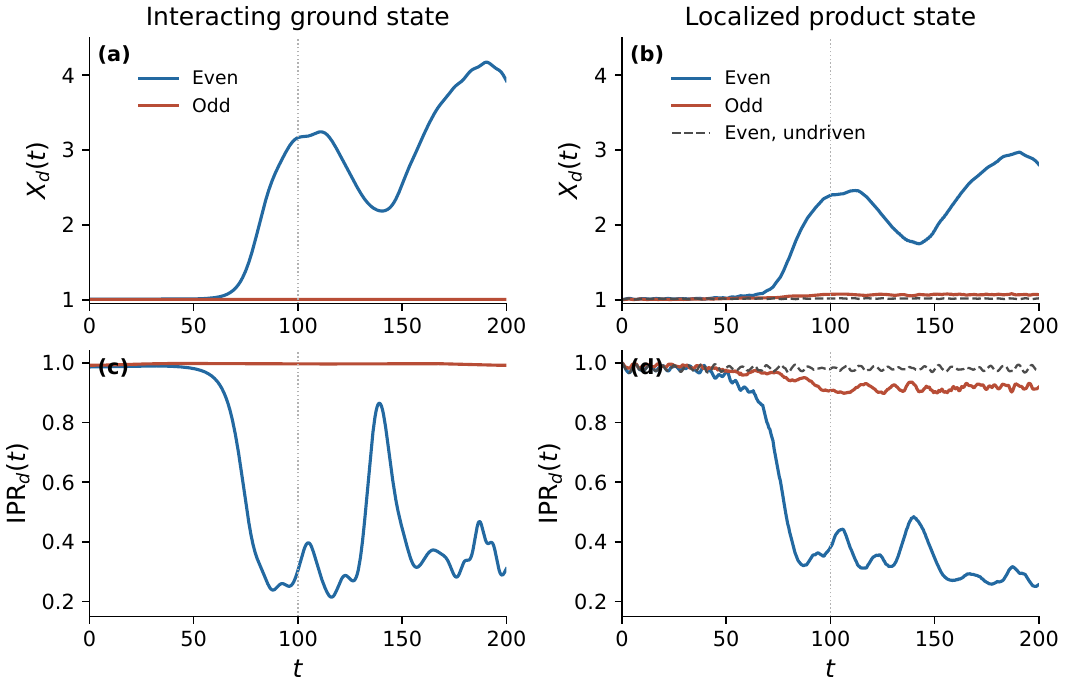}
\caption{Parity-resolved impurity dynamics at $\Delta=2$ with all other Hamiltonian parameters fixed. Left: evolution from the lowest interacting state in each sector. Right: evolution from a site-localized impurity and the lowest isolated host state in each sector. Blue and red curves denote even and odd parity. Dashed gray curves show the undriven even-sector product-state control at fixed $\mu=0$. The vertical dotted lines mark the turning point of the driven protocol.}\label{fig:trajectories}
\end{figure*}
To examine the dependence on host parity without changing the Hamiltonian, the driving protocol, or the type of initial-state preparation, we perform the four evolutions defined by Eqs.~\eqref{eq:ground} and \eqref{eq:quench} at $\Delta=2$ (Fig.~\ref{fig:trajectories}). The initial centers for the interacting even and odd states are $1.007$ and $1.004$, respectively. Both initial impurity densities are therefore strongly concentrated at site 1, since $1-p_1(0)\leq X_d(0)-1$. During the drive, the even-sector center reaches $4.17$, while the odd-sector center remains within $0.005$ of site 1 at the sampled times. The minimum IPR values are $0.215$ and $0.991$, respectively. This comparison is the main result of the present study: markedly different impurity dynamics is observed in the two parity sectors at identical Hamiltonian parameters and under identical driving.

The localized-product-state trajectories exhibit the same qualitative sector dependence. The even-sector center reaches $2.97$, whereas the odd-sector center does not exceed $1.081$. For the localized-product-state preparation, the initial impurity density is exactly the same in both parity sectors. Nevertheless, the subsequent impurity dynamics differs between sectors. Moreover, comparing the localized-product-state and interacting-ground-state trajectories within the even sector shows that the dynamics also depends on the preparation within a sector. In particular, parity cannot uniquely determine the trajectory.

To assess the contribution of the external drive, we also evolve the even-sector product state at fixed $\mu=0$. Without the drive, the center remains below $1.023$ and the minimum IPR is $0.966$, compared with a maximum center of $2.971$ and a minimum IPR of $0.250$ in the driven case. For this pairing amplitude the pronounced spreading cannot be explained by the sudden introduction of the impurity alone. Table~\ref{tab:trajectory} summarizes the driven and undriven results for both sectors.
\begin{table}[b]
\caption{Impurity observables at $\Delta=2$ from the independently integrated trajectories. Extrema are evaluated at the sampled times. G and Q denote the interacting-ground-state and localized-product-state preparations.}\label{tab:trajectory}
\begin{ruledtabular}
\begin{tabular}{lrrrr}
State & $P$ & $\max X_d$ & $X_d(T)$ & $\min\mathrm{IPR}_d$\\
\hline
G, driven & $+1$ & 4.174 & 3.927 & 0.215\\
G, driven & $-1$ & 1.004 & 1.004 & 0.991\\
Q, driven & $+1$ & 2.971 & 2.807 & 0.250\\
Q, driven & $-1$ & 1.080 & 1.069 & 0.897\\
Q, undriven & $+1$ & 1.022 & 1.018 & 0.966\\
Q, undriven & $-1$ & 1.011 & 1.004 & 0.978\\
\end{tabular}
\end{ruledtabular}
\end{table}

\section{Parity-dependent conditional electronic energies}\label{sec:energy}
\subsection{Static-impurity limit}
To investigate a possible energetic origin of the sector dependence, we first take $t_d=0$ and fix the impurity at a site $j$. The electronic Hamiltonian conditioned on this position is
\begin{equation}\label{eq:conditional}
 H_c^{(j)}(\mu)=H_c(\mu)+Un_j^c.
\end{equation}
The impurity changes the local chemical potential at its site from $\mu+w_j$ to $\mu+w_j-U$. For a given instantaneous value of $\mu$, denote the lowest energy of Eq.~\eqref{eq:conditional} in parity sector $P$ by $\varepsilon_{j,P}(\mu)$. The relative energy
\begin{equation}\label{eq:V}
 V_{j,P}(\mu)=\varepsilon_{j,P}(\mu)-\varepsilon_{1,P}(\mu)
\end{equation}
compares the lowest electronic energies for an impurity at site $j$ and at the initial boundary, within the same sector. A negative value indicates an energetically favorable alternative impurity position in the static limit. These energy differences compare static configurations; they do not give transition rates or determine the impurity trajectories, since the host need not remain in its lowest conditional state when the impurity moves.

\begin{figure*}[!t]
\centering\includegraphics[width=0.87\textwidth]{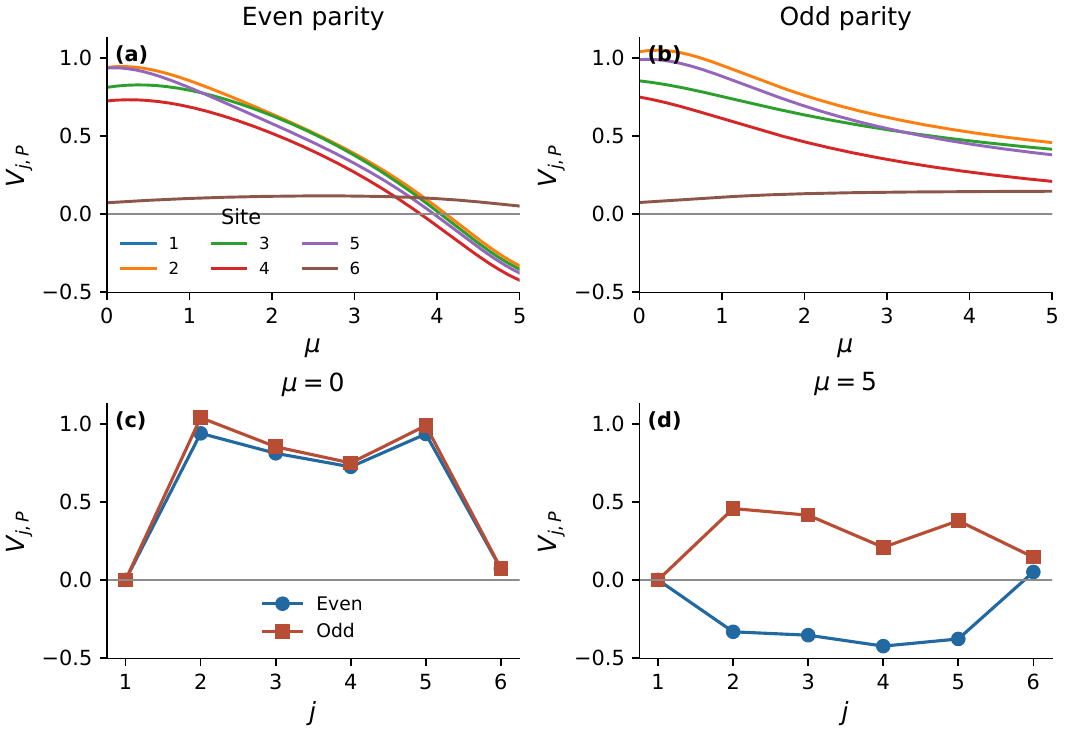}
\caption{Relative conditional electronic energies $V_{j,P}$ in the static-impurity limit at $\Delta=2$. (a,b) Relative electronic energies for an impurity fixed at each lattice site as functions of the chemical potential, for even and odd host parity, respectively. (c,d) Spatial energy profiles at the beginning of the drive ($\mu=0$) and its turning point ($\mu=5$). All energies are measured relative to site 1 in the corresponding sector. The host disorder and $U$ are unchanged from the dynamical calculation.}\label{fig:conditional_energies}
\end{figure*}
Figure~\ref{fig:conditional_energies} shows the relative electronic energies $V_{j,P}$ defined in Eq.~\eqref{eq:V} for all six impurity positions at $\Delta=2$. At $\mu=0$, the lowest interior configuration costs $0.725$ in the even sector and $0.750$ in the odd sector relative to site 1. The opposite boundary is also higher in energy. Both sectors therefore favor the initial boundary. As the chemical potential increases, the relative energies of the interior impurity positions decrease in both sectors, but more strongly in the even sector. At $\mu=5$, all four interior impurity positions are energetically favorable relative to site 1 in the even sector, with the lowest relative energy $V_{4,+}=-0.424$. In the odd sector, all other impurity positions remain higher in energy than site 1; the lowest relative energy among the interior positions is $V_{4,-}=+0.209$. The reversal of the boundary--interior energy ordering in the even sector, absent in the odd sector at these parameters, is consistent with the contrasting dynamics in Fig.~\ref{fig:trajectories}.

\subsection{Connection with the quasiparticle spectrum}
The conditional Hamiltonian is quadratic in the electronic operators. For fixed $j$ and $\mu$ it can be diagonalized by a Bogoliubov transformation,
\begin{equation}
 H_c^{(j)}=E_j^{(0)}+\sum_{\nu=1}^N E_{j\nu}\gamma_{j\nu}^\dagger\gamma_{j\nu},
\end{equation}
where $E_{j\nu}\geq0$. The quasiparticle vacuum has energy $E_j^{(0)}$ and parity $P_j^{(0)}$. Each quasiparticle creation operator reverses the host parity. Away from a zero-energy degeneracy, the lowest state of the opposite parity is therefore obtained by occupying the lowest quasiparticle level, $E_{j1}=\min_\nu E_{j\nu}$. It follows that
\begin{equation}
 \varepsilon_{j,P}=E_j^{(0)}+\frac{1-PP_j^{(0)}}{2}E_{j1}.
\end{equation}
In particular,
\begin{equation}\label{eq:signedgap}
 \varepsilon_{j,-}-\varepsilon_{j,+}=P_j^{(0)}E_{j1}.
\end{equation}
Subtracting the corresponding relation for site 1 yields
\begin{equation}\label{eq:relative_energy_difference}
 V_{j,-}-V_{j,+}=P_j^{(0)}E_{j1}-P_1^{(0)}E_{11}.
\end{equation}
At a zero-energy degeneracy the signed energy difference vanishes. Equation~\eqref{eq:relative_energy_difference} shows that the difference between $V_{j,-}$ and $V_{j,+}$ is determined by how the signed lowest quasiparticle energy $P_j^{(0)}E_{j1}$ changes with impurity position. A nonzero even--odd energy splitting at a fixed site is not sufficient: if this splitting is independent of the impurity position, then $V_{j,-}=V_{j,+}$ for every $j$. This provides a spectral interpretation of Fig.~\ref{fig:conditional_energies}, without assuming that the relevant excitation is a Majorana edge mode throughout the cycle.

The connection with the response of the host to the chemical-potential drive can also be expressed directly in terms of its particle number. By the Hellmann--Feynman theorem, away from degeneracies within a given parity sector,
\begin{equation}\label{eq:relative_energy_derivative}
 \partial_\mu V_{j,P}=-\big(\langle N_c\rangle_{j,P}-\langle N_c\rangle_{1,P}\big),
\end{equation}
where the expectation values are taken in the respective lowest conditional electronic states. Thus the dependence of $V_{j,P}$ on $\mu$ is determined by the difference in the mean host particle number between the configurations with the impurity at sites $j$ and 1. Integrating from $\mu=0$ to $\mu_{\max}$ gives
\begin{equation}
 \begin{aligned}
 &V_{j,P}(\mu_{\max})-V_{j,P}(0)\\
 &\quad=-\int_0^{\mu_{\max}}d\mu\,
 \big(\langle N_c\rangle_{j,P}-\langle N_c\rangle_{1,P}\big).
 \end{aligned}
\end{equation}
The stronger decrease of $V_{j,+}$ for interior sites in Fig.~\ref{fig:conditional_energies} therefore implies a larger particle-number difference integrated over the chemical potential in the even sector. These are properties of the static conditional states, not of the time-evolved host state. Host parity restricts the allowed particle-number components of a state, but does not fix its mean particle number.

\subsection{Finite impurity hopping}
For $t_d\ne0$, write the exact state as $|\Psi(t)\rangle=\sum_j|j\rangle_d|\chi_j(t)\rangle_c$. The Schr\"odinger equation becomes
\begin{equation}\label{eq:coupled}
 i\partial_t|\chi_j\rangle=H_c^{(j)}|\chi_j\rangle
 -t_d(|\chi_{j-1}\rangle+|\chi_{j+1}\rangle),
\end{equation}
with $|\chi_0\rangle=|\chi_{N+1}\rangle=0$. The conditional electronic states all belong to the same conserved parity sector, and $p_j=\langle\chi_j|\chi_j\rangle$.

If the host remains in its lowest conditional state $|g_{j,P}(t)\rangle$ at each impurity position, one may approximate $|\chi_j\rangle\simeq A_j|g_{j,P}\rangle$. Projecting Eq.~\eqref{eq:coupled} onto these states gives
\begin{align}\label{eq:projection}
 i\dot A_j={}&[\varepsilon_{j,P}-i\langle g_{j,P}|\dot g_{j,P}\rangle]A_j\nonumber\\
 &-t_d\sum_{k=j\pm1}\langle g_{j,P}|g_{k,P}\rangle A_k.
\end{align}
The magnitude of the projected hopping between neighboring sites $j$ and $j+1$ is
\begin{equation}\label{eq:effective_hopping}
 t_{d,j,P}^{\mathrm{eff}}(t)=t_d\left|\langle g_{j,P}(t)|g_{j+1,P}(t)\rangle\right|.
\end{equation}
Thus both the relative conditional electronic energies and the overlaps between conditional states can depend on host parity. The projection neglects transitions to excited conditional electronic states, which may contribute during the drive and are generally populated by the localized-product-state preparation. The static energy comparison alone therefore cannot quantitatively describe the impurity trajectories. Testing Eq.~\eqref{eq:projection} against the exact dynamics would be necessary to determine the accuracy of this approximation.

\subsection{Parity-dependent hopping: two-site example}\label{sec:two_site}

The dependence of the effective impurity hopping on host parity can be illustrated analytically for a clean two-site chain. The electronic occupation-number bases in the two parity sectors are
\begin{equation}
 \mathcal B_+=\{|00\rangle,|11\rangle\},\qquad
 \mathcal B_-=\{|10\rangle,|01\rangle\}.
\end{equation}
With $|11\rangle=c_1^\dagger c_2^\dagger|00\rangle$, the conditional Hamiltonians for an impurity fixed at site 1 are
\begin{equation}
 \begin{aligned}
 H_{c,+}^{(1)}&=\begin{pmatrix}0&\Delta\\\Delta&U-2\mu\end{pmatrix},\\
 H_{c,-}^{(1)}&=\begin{pmatrix}U-\mu&-t_c\\-t_c&-\mu\end{pmatrix}.
 \end{aligned}
\end{equation}
In the even sector, both sites have equal occupations in each basis state. Moving the impurity to site 2 therefore leaves the electronic Hamiltonian unchanged. For a nondegenerate lowest state (in particular, for $\Delta\ne0$), $|g_{1,+}\rangle=|g_{2,+}\rangle=\alpha|00\rangle+\beta|11\rangle$ in a common phase convention. In the odd sector, the single host fermion preferentially occupies the site opposite to the impurity. The lowest conditional states are
\begin{align}
 |g_{1,-}\rangle&=\sin\theta\,|10\rangle+\cos\theta\,|01\rangle,\nonumber\\
 |g_{2,-}\rangle&=\cos\theta\,|10\rangle+\sin\theta\,|01\rangle,
\end{align}
where $\tan(2\theta)=2t_c/U$ and $0<\theta<\pi/4$ for $U,t_c>0$. Substituting these states into Eq.~\eqref{eq:effective_hopping} gives
\begin{equation}
 \begin{aligned}
 t_{d,+}^{\mathrm{eff}}&=t_d,\\
 t_{d,-}^{\mathrm{eff}}&=t_d\sin(2\theta)
 =\frac{2t_ct_d}{\sqrt{U^2+4t_c^2}}\simeq\frac{2t_ct_d}{U},
 \end{aligned}
\end{equation}
where the last approximation holds for $U\gg t_c$. Thus the rearrangement of the electronic state accompanying impurity motion can suppress its effective hopping in a parity-dependent manner. In this clean two-site example the uniform chemical-potential modulation cannot change the impurity dynamics: in the even sector the host and impurity Hamiltonians separate, whereas in the odd sector $N_c=1$ and the modulation adds only a scalar to the Hamiltonian. Moreover, the ordering of the projected hoppings need not persist for longer chains. The example thus illustrates how the structure of the host states can affect impurity tunneling, but it does not explain the driven six-site dynamics by itself.

\section{Discussion}\label{sec:discussion}
The drive acts on the host rather than directly on the impurity. The exact equation for the impurity center is
\begin{equation}
 \frac{dX_d}{dt}=it_d\sum_{j=1}^{N-1}\langle d_{j+1}^\dagger d_j-d_j^\dagger d_{j+1}\rangle_t.
\end{equation}
The impurity current operator commutes with host parity; consequently, parity conservation alone does not impose a vanishing current. Instead, the different electronic states in the two sectors can lead to different relative energies of impurity positions and different projected hopping amplitudes. In the noninteracting limit $U=0$, the host and impurity evolutions factorize and the drive cannot influence the impurity. At $t_d=0$, the impurity density is conserved exactly.

An additional exact reference is the zero-pairing limit. At $\Delta=0$, $[H(0),N_c]=0$, and the evolution operator factorizes as
\begin{equation}
 \mathcal U(t,0)=e^{-iH(0)t}\exp\left[iN_c\int_0^t\mu(t')\,dt'\right].
\end{equation}
Because the impurity observables commute with $N_c$, the uniform chemical-potential drive cannot affect them in this limit, for either preparation. The ground-state preparation is stationary, while the localized product state may evolve under $H(0)$.

The restoration of the initial Hamiltonian at $t=T$ does not imply restoration of the initial state. For the interacting-ground-state preparation, if the instantaneous lowest state in the conserved sector remains nondegenerate and gapped from other states in that sector, sufficiently slow driving would return it to its initial state up to a phase. The large residual displacement for the interacting even-sector state at $\Delta=2$ shows that this adiabatic return is not realized for the protocol studied. We have not determined the minimum gap within the sector or the sweep duration required for adiabatic following. For the localized-product-state preparation, phase accumulation between the populated eigenstates can generate nontrivial evolution even without the drive. The undriven control isolates the role of the drive at the selected amplitude.

The clean infinite Kitaev chain at nonzero pairing has a bulk gap closing at $|\mu|=2t_c$~\cite{kitaev2001unpaired}; the present protocol crosses the positive clean-system boundary at $t\simeq43.6$ and $156.4$. These times correspond to the bulk gap closing of the clean host, not to established transition points of the finite interacting disordered system. In particular, the absolute ground-state parity of a finite open chain is not by itself a bulk topological diagnostic. The present results are preliminary: they establish a parity-dependent spatial response for one finite sample and one driving protocol, but do not establish its generality or its persistence with increasing system size. Further calculations will address additional disorder realizations, longer chains, and different sweep durations. A quantitative comparison with the projected dynamics and an analysis of the conditional host states will be needed to clarify the microscopic mechanism.

\section{Conclusion}

We have presented preliminary results on the effect of host fermion parity on the dynamics of a mobile impurity in a driven Kitaev chain. Our main observation is that a cyclic modulation of the host chemical potential produces markedly different impurity dynamics in the two conserved parity sectors. For the six-site chain and the representative pairing amplitude $\Delta=2t_c$, the impurity remains concentrated near its initial boundary in the odd sector, whereas it spreads away from the boundary in the even sector. This contrast is observed at identical Hamiltonian parameters for both initial-state preparations considered here.

The impurity--host interaction can change the relative ordering of the lowest even- and odd-parity states. Consequently, preparation of the interacting ground state and sudden introduction of a localized impurity into the isolated host can select different sectors of the same Hamiltonian. This provides a way of preparing states with distinct dynamical responses to the same external drive.

The static-impurity calculations show that the relative energies of different impurity positions depend on host parity. At the turning point of the drive, interior positions are energetically favorable relative to the initial boundary in the even sector, whereas the initial boundary remains the lowest-energy position in the odd sector. The difference between the two sectors in these relative energies is determined by the position dependence of the signed lowest Bogoliubov quasiparticle energy. The clean two-site example further illustrates how the rearrangement of the host state accompanying impurity motion can suppress the projected hopping in one parity sector. These results suggest two possible contributions to the contrasting dynamics. Parity conservation alone does not forbid impurity motion, and the static electronic energies alone do not determine the impurity trajectories.

Further work will extend the calculations to larger chains and additional disorder realizations, examine the dependence on the driving protocol, and investigate the microscopic differences between the host states in the two parity sectors. These steps are necessary to establish the robustness of the effect and to develop a quantitative description of parity-dependent impurity dynamics.

\bibliography{bibl}
\end{document}